\documentclass[aps,prd,preprint,superscriptaddress]{revtex4-2}

\usepackage{amsmath,amssymb,amsfonts}
\usepackage{graphicx}
\usepackage{bm}
\usepackage{booktabs}
\usepackage{xcolor}
\usepackage[colorlinks=true,citecolor=blue,urlcolor=blue,linkcolor=blue]{hyperref}

\newcommand{\mpl}{M_{\rm Pl}}

\newcommand{\eq}[1]{Eq.~(\ref{#1})}
\newcommand{\sref}[1]{Section~\ref{#1}}
\newcommand{\fref}[1]{FIG.~\ref{#1}}
\newcommand{\tref}[1]{TABLE~\ref{#1}}

\newcommand{\fn}[2]{\mathinner{#1\mathopen{\left(#2\right)}}}

\newcommand{\eqs}[2]{Eqs.~(\ref{#1}) and (\ref{#2})}

\definecolor{colS1}{HTML}{C62828}
\definecolor{colS2}{HTML}{1565C0}
\definecolor{colP1}{HTML}{546E7A}
\definecolor{colBeta}{HTML}{263238}
\definecolor{colTn}{HTML}{00796B}
\definecolor{colN}{HTML}{7B1FA2}
\definecolor{colGam}{HTML}{00838F}
\definecolor{colI}{HTML}{2E7D32}
\definecolor{colP}{HTML}{EF6C00}

\DeclareRobustCommand{\lsolid}[1]{{\color{#1}\rule[0.5ex]{1.3em}{1.5pt}}}
\DeclareRobustCommand{\ldash}[1]{{\color{#1}\rule[0.5ex]{0.52em}{1.5pt}\hspace{0.22em}\rule[0.5ex]{0.52em}{1.5pt}}}
\DeclareRobustCommand{\ldashdot}[1]{{\color{#1}\rule[0.5ex]{0.55em}{1.5pt}\hspace{0.16em}\rule[0.5ex]{0.16em}{1.5pt}\hspace{0.16em}\rule[0.5ex]{0.55em}{1.5pt}}}
\DeclareRobustCommand{\ldot}[1]{{\color{#1}\rule[0.5ex]{0.15em}{1.5pt}\hspace{0.15em}\rule[0.5ex]{0.15em}{1.5pt}\hspace{0.15em}\rule[0.5ex]{0.15em}{1.5pt}\hspace{0.15em}\rule[0.5ex]{0.15em}{1.5pt}}}

\begin{document}

\title{Double Thermal Inflation with a PeV-Scale Flaton: Moduli Dilution and Gravitational Wave Signatures}

\author{Hyukjung Kim}
\email{curi951007@gmail.com}
\affiliation{Lunit Inc., Gangnam-daero, Gangnam-gu 06241, Seoul, Republic of Korea}

\author{Heeseung Zoe}
\email{heeseungzoe@iyte.edu.tr}
\affiliation{Department of Physics, Izmir Institute of Technology, Gülbahçe, Urla 35430, Izmir, Turkiye}

\date{\today}

\begin{abstract}
We study two successive stages of thermal inflation driven by two flatons, $S$ and $\phi$, both ending via first-order phase transitions, to dilute cosmological moduli and generate a stochastic gravitational-wave (GW) background. We evolve the four-component Boltzmann system continuously across both transitions using physical flaton decay widths, and determine the post-transition energy partition from bubble-wall reflection friction. At the first exit, the bubble walls run away and transfer negligible energy into radiation. When $S$ has a PeV-scale mass, however, its decay sustains a thermal bath during the intermediate matter-dominated era that keeps $\phi$ trapped until the second vacuum dominates, without requiring rapid reheating at the first exit. At the second exit, reflection friction yields a scalar-wall energy fraction $\kappa_\phi \simeq 0.5$--$0.8$, whereas first-stage GWs are strongly diluted. For a TeV modulus with relic abundance below $10^{-16}$, we find a viable mass window $m_S \simeq 1.4$--$5.1\,\mathrm{PeV}$ with a second-exit GW peak at $f \simeq 1.5$--$1.7\,\mathrm{Hz}$. At our benchmark point, the four-year BBO signal-to-noise ratio reaches $\mathrm{SNR} \simeq 10$ from scalar walls alone and $\mathrm{SNR} \simeq 32$ when reflected-particle shells are included in the bulk-flow model. Finally, we show that this PeV--TeV mass hierarchy arises naturally in sequestered Large Volume Scenario compactifications.
\end{abstract}

\maketitle
\newpage

\section{Introduction}\label{sec:introduction}
Thermal inflation provides a short period of low-scale vacuum domination that can reduce the abundance of long-lived relics, notably coherently oscillating moduli, generated after primordial inflation~\cite{Coughlan:1983ci,deCarlos:1993wie,Lyth:1995hj,Lyth:1995ka,Asaka:1999xd}. A flaton field is held near the symmetric point by thermal corrections despite having a tachyonic soft mass at zero temperature~\cite{Barreiro:1996dx,Dolan:1973qd,Quiros:1999jp}.  Once the vacuum energy becomes dominant, a few to roughly ten $e$-folds of accelerated expansion can occur before the field evolves toward its large expectation value.
Thermal inflation modifies the evolution of primordial curvature perturbations on small scales~\cite{Hong:2015oqa, Bae:2022gkv} and generates additional curvature perturbations arising from temperature fluctuations during thermal inflation~\cite{Bae:2025vkn} and stochastic bubble percolation during the first-order phase transition at its end~\cite{Kim:2026mbd}.

A thermal-inflation exit can proceed through a first-order phase transition, producing expanding bubbles that source stochastic gravitational waves (GWs)~\cite{Easther:2008sx,Kim:2026mal}. In single-flaton models, however, modulus dilution and GW observability pull in opposite directions. A larger flaton expectation value prolongs inflation and improves relic dilution, but it also suppresses the flaton decay width, lengthens the subsequent matter-dominated era, and redshifts the GW signal before the final radiation era. The present-day amplitude therefore depends on the entire entropy history, as well as on the strength and duration of the transition. Related GW signals from flat scalar potentials with a lepton-number-breaking first-order transition have also been studied~\cite{Barenboim:2025jai}.

Double thermal inflation was introduced to improve the dilution of cosmological moduli~\cite{Lyth:1995ka}, and its implementation in a Large Volume Scenario (LVS) was shown to solve the light-volume-modulus problem under suitable assumptions~\cite{Choi:2012ye}. Two-singlet flat-direction constructions have also been studied in connection with the Higgs sector~\cite{Choi:2009qd}. In this work, we ask whether two successive stages of thermal inflation, driven by flatons $S$ and $\phi$, can separate these two roles, with the first high-scale stage diluting the moduli and the second lower-scale first-order exit producing a GW signal that is redshifted only by a comparatively short final matter era.

The viability of this scenario depends on how the first vacuum energy heats the bath that traps $\phi$, how the second vacuum energy splits between scalar bubble walls and reflected particles, and what decay temperatures follow from the physical flaton decay widths. We treat all of these within a single continuous Boltzmann evolution, compute the bubble-wall energy partition from elastic reflection friction, and evaluate detectability using four-year signal-to-noise ratios. Because first-stage walls run away with negligible plasma heating, a TeV-scale first flaton decays too slowly to keep $\phi$ trapped without rapid reheating at the first exit. We therefore focus on a PeV-scale first flaton with $m_S \sim \text{few}\,\mathrm{PeV}$ and no rapid reheating after the first exit, where the decay of $S$ sustains the intermediate bath. Such a hierarchy among a PeV first flaton, a TeV second flaton, and a TeV modulus can also be realized in sequestered LVS compactifications~\cite{Balasubramanian:2005zx,Blumenhagen:2009gk,Aparicio:2014wxa,Choi:2012ye}. 

The paper is organized as follows. In \sref{sec:model}, we introduce the two-flaton effective potential, the bounce action, and the phase-transition rates. In \sref{sec:cosmology}, we study the cosmological evolution and gravitational-wave signatures, taking into account the continuous Boltzmann background, modulus dilution, bubble-wall dynamics, and GW detectability. In \sref{sec:viability}, we combine these constraints to determine the viable PeV parameter space and discuss a sequestered LVS UV realization of the PeV--TeV mass hierarchy. In \sref{sec:conclusion}, we present our conclusions.

\section{Model}\label{sec:model}

\subsection{Effective potential of two flatons}
To describe double thermal inflation consisting of a two-stage first-order phase transition, we consider an effective potential of two independent flatons, $S$ and $\phi$. The tree-level potential takes the form
\begin{equation}
     V_{\text{tree}}(S,\phi)=V_{0,S}+V_{0, \phi}-m_S^2S^2-m_\phi^2\phi^2+\lambda_SS^4+\lambda_\phi\phi^4,
 \label{eq:V_tree}
\end{equation}
where the effective quartic couplings and vacuum expectation values are fixed by the flaton masses and vacuum energies,
\begin{equation}
 \lambda_S=\frac{m_S^4}{4V_{0, S}},\qquad s_0=\frac{\sqrt{2V_{0, S}}}{m_S},\qquad
 \lambda_\phi=\frac{m_\phi^4}{4V_{0, \phi}},\qquad v=\frac{\sqrt{2V_{0, \phi}}}{m_\phi}.
 \label{eq:params}
\end{equation}
With $V_{0, S} \gg V_{0, \phi}$ and $m_S \gg m_\phi$, there are three phases in $(|S|,|\phi|)$ field space: the symmetric origin $\mathrm{I}=(0,0)$ at energy $V_{0, S}+V_{0, \phi}$, the intermediate phase $\mathrm{II}=(s_0,0)$ at energy $V_{0, \phi}$, and the global vacuum $\mathrm{III}=(s_0,v)$ at zero energy. Specifically, we consider a PeV-scale first flaton ($m_S \sim \text{few}\,\mathrm{PeV}$) and a TeV-scale second flaton ($m_\phi = 1\,\mathrm{TeV}$).

To sustain two successive eras of thermal inflation, finite-temperature corrections from the thermal plasma must stabilize each flaton at the origin. The finite-temperature effective potential is
\begin{equation}
    V_{\rm eff}(S,\phi,T) = V_{\rm tree}(S,\phi) + V_T(S,\phi,T),
\end{equation}
where
\begin{equation}
 V_T(S,\phi,T)=\frac{T^4}{2\pi^2}\left[\sum_i n_{B,i}\fn{J_B}{\frac{M_{B,i}^2}{T^2}}-\sum_j n_{F,j}\fn{J_F}{\frac{M_{F,j}^2}{T^2}}\right],
 \label{eq:V_T}
\end{equation}
with the thermal bosonic and fermionic functions
\begin{align}
\fn{J_B}{u^2}
&=
\int_0^\infty dx\,x^2
\log\left(
1-e^{-\sqrt{u^2+x^2}}
\right),
\\
\fn{J_F}{u^2}
&=
\int_0^\infty dx\,x^2
\log\left(
1+e^{-\sqrt{u^2+x^2}}
\right).
\label{eq:Jfdef}
\end{align}

Each field $X \in \{S,\phi\}$ couples to its own thermal bath of $n_B$ bosonic and $n_F$ fermionic degrees of freedom with Yukawa coupling $\lambda$ and gauge coupling $g$. Following \cite{Easther:2008sx}, the thermally corrected field-dependent masses are
\begin{equation}
 M_{B,X}^2(|X|,T) = m_{b,0,X}^2 + \frac{1}{2}\lambda^2|X|^2 + \left(\frac{1}{4}\lambda^2 + \frac{2}{3}g^2\right)T^2,
 \qquad
 M_{F,X}^2(|X|,T) = \frac{1}{2}\lambda^2|X|^2 + \frac{1}{6}g^2 T^2,
 \label{eq:thermal_masses}
\end{equation}
with $m_{b,0,X} = m_X$. Throughout our analysis we adopt the representative trapping-bath parameters $(n_B, n_F) = (20, 20)$, $\lambda = 1.09$, and $g = 1.05$~\cite{Easther:2008sx}. To illustrate the phase-transition dynamics and cosmological evolution concretely, we introduce a primary benchmark point P1, summarized in \tref{tab:p1}, which lies inside the cosmologically viable and BBO-detectable region established in \sref{sec:viability}.

\begin{figure}[!ht]
\centering
\includegraphics[width=0.98\textwidth]{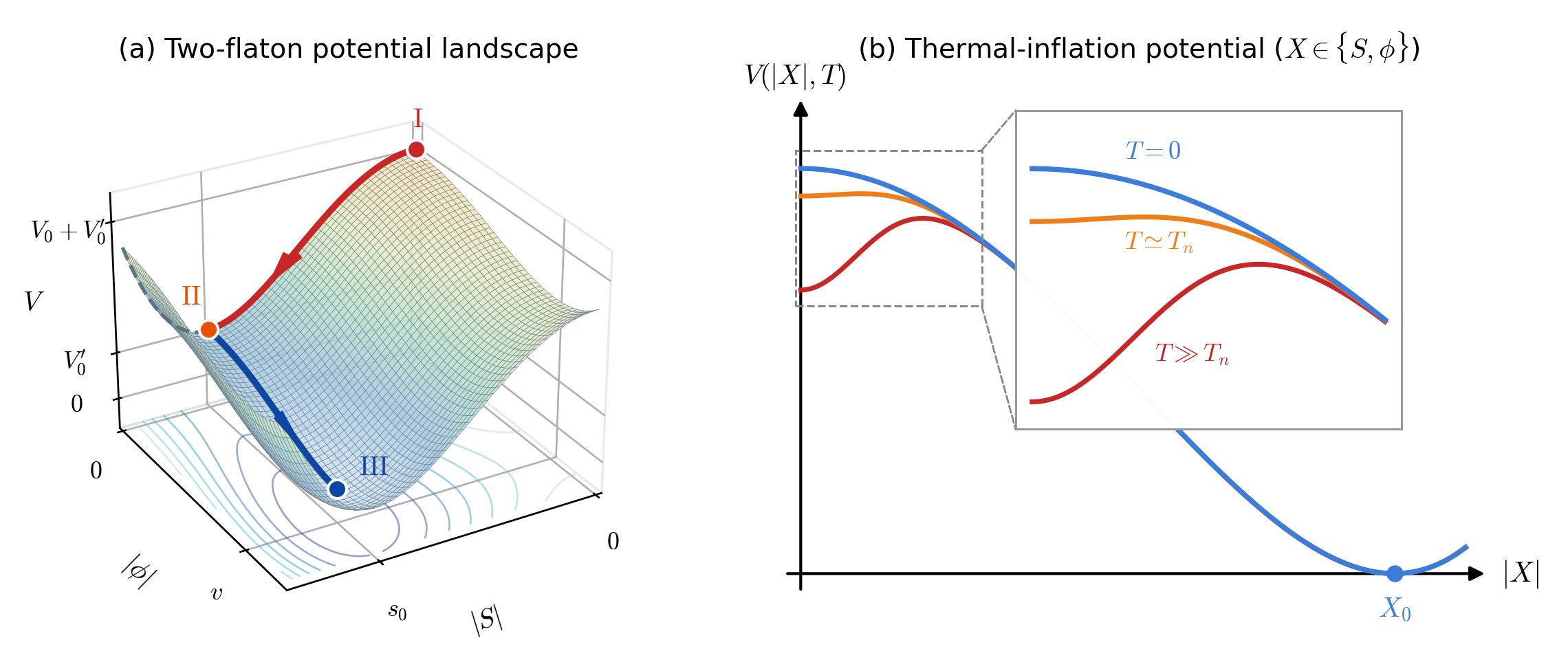}
\caption{Schematic structure of the two-flaton effective potential. (a)~Zero-temperature potential surface $V(|S|,|\phi|)$ showing the elevation hierarchy $V_{0, S} \gg V_{0, \phi}$ and sequential transition path $\mathrm{I} \to \mathrm{II} \to \mathrm{III}$, with $S$ settling into the valley minimum at $|S| = s_0$ before $\phi$ transitions to $|\phi| = v$. (b)~Generic finite-temperature slice $V(|X|,T)$ along either flaton $X \in \{S,\phi\}$.}
\label{fig:schematic}
\end{figure}

The resulting potential landscape and scale hierarchy are illustrated schematically in \fref{fig:schematic}. Above the critical temperature of each stage, thermal corrections stabilize the symmetric phase as the global minimum. As the Universe cools below the critical scale, the origin becomes a metastable false vacuum separated from the true minimum by a narrow thermal barrier. The two transitions therefore proceed sequentially along $\mathrm{I} \to \mathrm{II} \to \mathrm{III}$, separated by a hierarchy of scales in both mass ($m_S \gg m_\phi$) and vacuum energy ($V_{0, S} \gg V_{0, \phi}$).

\begin{table}[!ht]
\caption{Model parameters of the primary benchmark P1 used throughout this work.}
\label{tab:p1}
\begin{ruledtabular}
\begin{tabular}{lcc}
Quantity & Symbol & Value\\\hline
First flaton mass, VEV & $m_S$, $s_0$ & $3\,\mathrm{PeV}$, $5.0\times 10^9\,\mathrm{TeV}$\\
First vacuum energy & $V_{0,S} = \tfrac12 m_S^2 s_0^2$ & $1.13\times 10^{26}\,\mathrm{TeV}^4$\\
Second flaton mass, VEV & $m_\phi$, $v$ & $1\,\mathrm{TeV}$, $1.0\times 10^7\,\mathrm{TeV}$\\
Second vacuum energy & $V_{0,\phi} = \tfrac12 m_\phi^2 v^2$ & $5.0\times 10^{13}\,\mathrm{TeV}^4$\\
Trapping bath ($S$ and $\phi$) & $(n_B, n_F, \lambda, g)$ & $(20, 20, 1.09, 1.05)$\\
Bath bosonic soft masses & $m_{b,0,S}$, $m_{b,0,\phi}$ & $m_S$, $m_\phi$\\
Modulus coupling & $c_1$, $c_2$ & $0.1$\\
\end{tabular}
\end{ruledtabular}
\end{table}

\subsection{Bounce action and phase transition rate} \label{subsec:bounce}
Both stages of thermal inflation end via a first-order phase transition~\cite{Kim:2026mal}, proceeding through the three-dimensional Euclidean bounce solution~\cite{Coleman:1977py,Callan:1977pt,Linde:1981zj}, with tunneling rate per unit volume
\begin{equation}
 \Gamma(T) = T^4 \left[\frac{S_3(T)}{2\pi T}\right]^{3/2} e^{-S_3(T)/T},
 \label{eq:gamma_nuc}
\end{equation}
where $S_3(T)$ is the $O(3)$-symmetric bounce action computed numerically along each field axis using $\texttt{cosmoTransitions}$~\cite{Wainwright:2011kj}. During a vacuum-dominated era, the expected number of bubbles nucleated per Hubble volume, the overlap volume fraction, and the surviving false-vacuum fraction are~\cite{Guth:1982pn,Turner:1992tz,Ellis:2019oqb}
\begin{equation}
 n(T) = \int_T^\infty \frac{dT'}{T'}\,\frac{\Gamma(T')}{H^4}, \qquad
 I(T) = \frac{4\pi}{3}\int_T^\infty \frac{dT'}{T'}\,\frac{\Gamma(T')}{H^4}\left(1 - \frac{T}{T'}\right)^3, \qquad
 P(T) = e^{-I(T)}.
 \label{eq:perc_diag}
\end{equation}
We define the nucleation temperature $T_n$ by $n(T_n) = 1$, the percolation temperature $T_p$ by $I(T_p) = 0.34$ ($P(T_p) \simeq 0.7$), and the completion temperature $T_{c_i}$ by $P(T_{c_i}) = 0.01$. The transition rate parameter is controlled by the rate derivative $\beta \equiv d\ln\Gamma/dt$; in a general, possibly non-adiabatically cooling bath,
\begin{equation}
 \frac{\beta}{H}=\frac{4\dot T}{HT}+\Big(\frac{3}{2B}-1\Big)\frac{\dot B}{H},\qquad B\equiv \frac{S_3(T)}{T},
 \label{eq:betarate}
\end{equation}
which reduces to the standard adiabatic form $\beta/H_* \simeq T\,d(S_3/T)/dT|_{T_*}$ when $\dot T = -HT$ and $B \gg 1$.

\begin{figure}[!ht]
\centering
\includegraphics[width=0.98\textwidth]{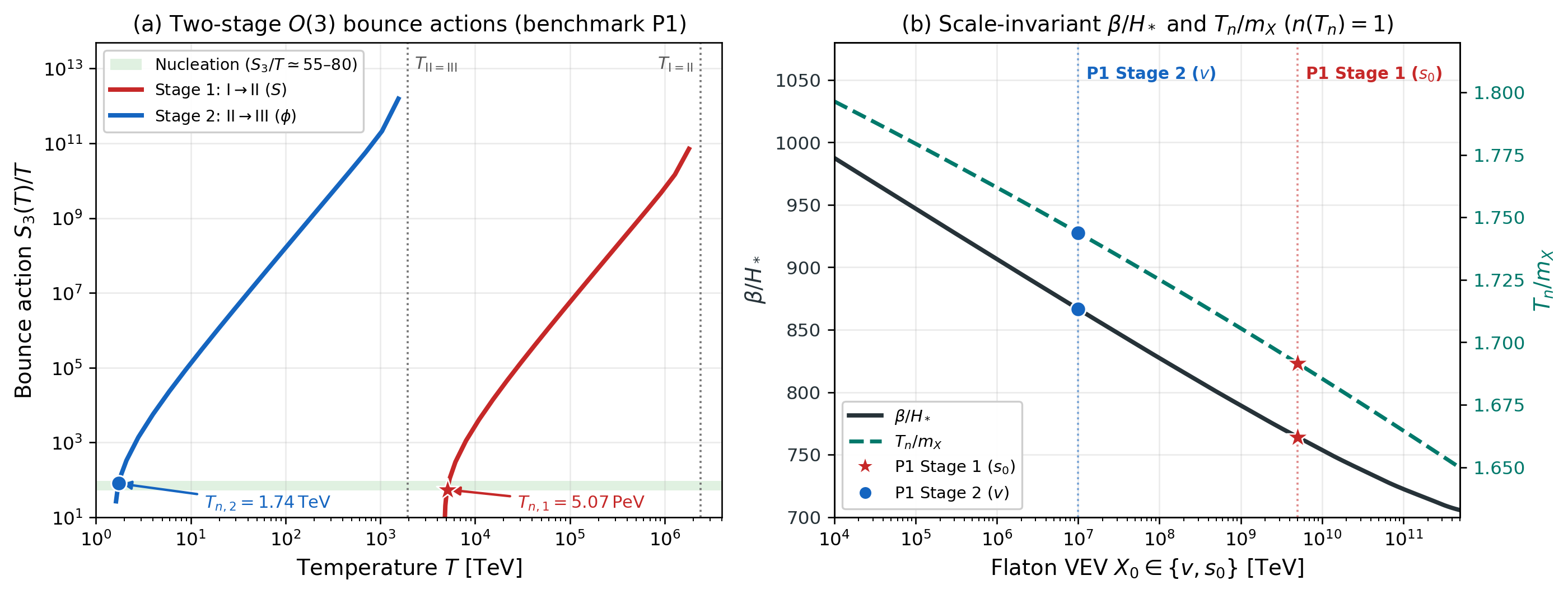}
\caption{Two-stage $O(3)$ bounce actions and scale-invariant phase-transition parameters for $m_{b,0,X} = m_X$ ($X \in \{S,\phi\}$). (a)~Full bounce actions $S_3(T)/T$ versus temperature $T$ at benchmark P1 (\lsolid{colS1}: Stage~1, $\mathrm{I}\to\mathrm{II}$; \lsolid{colS2}: Stage~2, $\mathrm{II}\to\mathrm{III}$). (b)~Scale-invariant $\beta/H_*$ (\lsolid{colBeta}, left axis) and $T_n/m_X$ (\ldash{colTn}, right axis) evaluated at $T_n$ as functions of the flaton VEV $X_0 \in \{v, s_0\}$.}
\label{fig:bounce}
\end{figure}

\begin{figure}[!ht]
\centering
\includegraphics[width=0.98\textwidth]{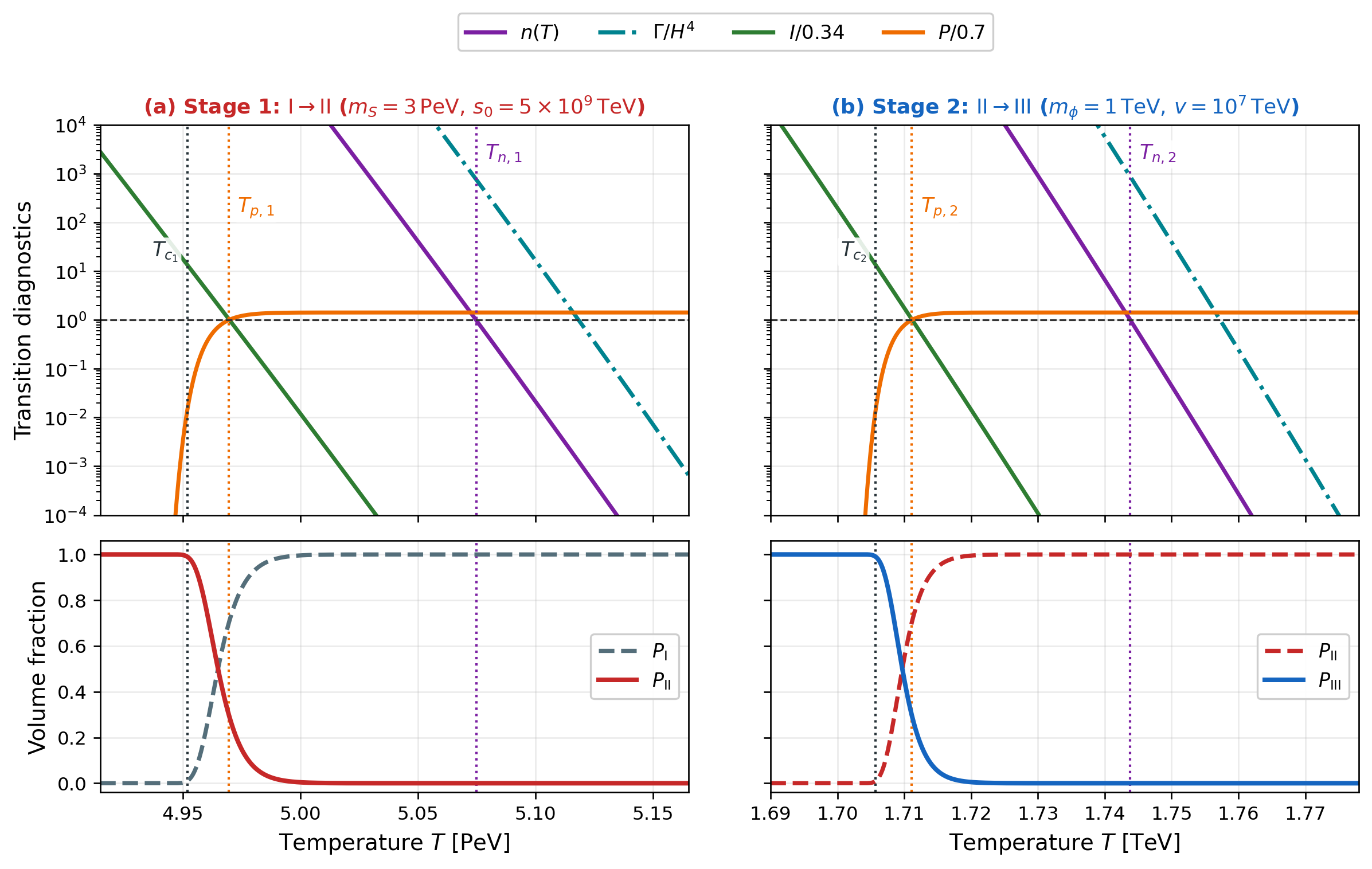}
\caption{Key phase-transition diagnostics from \eq{eq:perc_diag} at benchmark P1 for (a)~Stage~1 ($\mathrm{I}\to\mathrm{II}$) and (b)~Stage~2 ($\mathrm{II}\to\mathrm{III}$). Top panels: \lsolid{colN}: $n(T)$; \ldashdot{colGam}: $\Gamma/H^4$; \lsolid{colI}: $I/0.34$; \lsolid{colP}: $P/0.7$, with vertical lines marking nucleation (\ldot{colN}: $T_n$), percolation (\ldot{colP}: $T_p$), and completion (\ldot{colBeta}: $T_{c_i}$). Bottom panels: phase volume fractions (\ldash{colP1}: $P_{\mathrm{I}}$, \lsolid{colS1}: $P_{\mathrm{II}}$ in Stage~1; \ldash{colS1}: $P_{\mathrm{II}}$, \lsolid{colS2}: $P_{\mathrm{III}}$ in Stage~2).}
\label{fig:percolation}
\end{figure}

\fref{fig:bounce} shows the two-stage $O(3)$ bounce actions and the resulting nucleation temperatures and transition rate parameters, while \fref{fig:percolation} zooms into the narrow transition windows at benchmark P1, with its characteristic parameters summarized in \tref{tab:p1_pt}. Because the quartic coupling $\lambda_X = m_X^2/(2X_0^2)$ is negligible near the origin~\cite{Kim:2026mal}, tunneling remains suppressed for $T \gg m_X$ and becomes dominant only near the spinodal temperature $T_{0,X}$ (\fref{fig:bounce}(a)). Since both sectors share the same thermal-potential form up to $m_X$ and $T/H_* = \sqrt{6}\,(T/m_X)(\mpl/X_0)$ depends on $m_X$ only through $T/m_X$, both stages follow the same universal curves in \fref{fig:bounce}(b), varying only logarithmically with $X_0$. With $\beta/H_* \sim \mathcal O(10^3) \gg 1$, nucleation, percolation, and completion occur in rapid succession well above $T_{0,X}$ (\fref{fig:percolation}).

\begin{table}[!ht]
\caption{Characteristic phase-transition temperatures and transition rate parameters $\beta/H_*$ (at $n(T_n) = 1$) for benchmark P1.}
\label{tab:p1_pt}
\begin{ruledtabular}
\begin{tabular}{lcccccc}
Transition & $T_{\rm deg}$ & $T_0$ & $T_n$ & $T_p$ & $T_{c_i}$ & $\beta/H_*$\\\hline
Stage 1 ($\mathrm{I}\to\mathrm{II}$, $S$) & $2.37\times10^3\,\mathrm{PeV}$ & $4.76\,\mathrm{PeV}$ & $5.075\,\mathrm{PeV}$ & $4.970\,\mathrm{PeV}$ & $4.952\,\mathrm{PeV}$ & $764$\\
Stage 2 ($\mathrm{II}\to\mathrm{III}$, $\phi$) & $1.94\times10^3\,\mathrm{TeV}$ & $1.59\,\mathrm{TeV}$ & $1.744\,\mathrm{TeV}$ & $1.711\,\mathrm{TeV}$ & $1.706\,\mathrm{TeV}$ & $867$\\
\end{tabular}
\end{ruledtabular}
\end{table}

\section{Cosmological evolution and gravitational waves}\label{sec:cosmology}

\subsection{Thermal history and Boltzmann evolution}\label{sec:background}
During primordial inflation, Hubble-induced shifts generically displace a light $1\,\mathrm{TeV}$ modulus $\mathcal M$ by $\Phi_{\rm osc} \sim \mpl$ from its low-energy minimum~\cite{Coughlan:1983ci,deCarlos:1993wie,Lyth:1995ka}. Once the Hubble rate drops to $H \sim m_{\mathcal M}$ ($H_{*,1} \ll m_{\mathcal M}$), $\mathcal M$ begins coherent oscillations and the cosmological background evolves through
\begin{equation}
 \mathrm{MD}_{\mathcal M}\to\mathrm{TI}_1\to \mathrm{MD}_S \to\mathrm{TI}_2\to \mathrm{MD}_\phi
 \to \mathrm{RD},
 \label{eq:history}
\end{equation}
where MD, TI, and RD indicate matter domination, thermal inflation, and radiation domination, respectively. 
Note that neither the intermediate era after $\mathrm{TI}_1$ nor the post-exit era after $\mathrm{TI}_2$ needs to be radiation dominated.

Between phase transitions,  the background obeys the four-component Boltzmann system
\begin{equation}
\begin{aligned}
 &\dot\rho_S+3H\rho_S=-\Gamma_S\rho_S,\qquad\dot\rho_\phi+3H\rho_\phi=-\Gamma_\phi\rho_\phi,\qquad\dot\rho_{\mathcal M}+3H\rho_{\mathcal M}=0,\\
 &\dot\rho_r+4H\rho_r=\Gamma_S\rho_S+\Gamma_\phi\rho_\phi,\qquad3M_{\rm Pl}^2H^2=\rho_r+\rho_S+\rho_\phi+\rho_{\mathcal M}+V_{\rm vac},
\end{aligned}
 \label{eq:boltzmann}
\end{equation}
with bath temperature $T = (\rho_r/A)^{1/4}$, $A \equiv \pi^2 g_*/30$, and $g_* = g_{*s} = 100$. At the two exits $t_{c_1}$ and $t_{c_2}$, the released vacuum energies are partitioned between radiation and oscillating flaton matter as
\begin{align}
 \rho_r(t_{c_1}^+)&=\rho_r(t_{c_1}^-)+r_1V_{0, S}, & \rho_S(t_{c_1}^+)&=(1-r_1)V_{0, S}, \label{eq:reheat1}\\
 \rho_r(t_{c_2}^+)&=\rho_r(t_{c_2}^-)+(1-\kappa_\phi)V_{0, \phi}, & \rho_\phi(t_{c_2}^+)&=\kappa_\phi V_{0, \phi}, \label{eq:partition2}
\end{align}
where $t_{c_i}^\mp$ denote the times immediately before and after the exit of each thermal inflation stage. Here, $r_1$ is the fraction of energy converted to radiation in Stage 1, while $\kappa_{\phi}$ is the fraction stored in scalar bubble walls in Stage 2, determined from bubble-wall dynamics.

Following standard flaton decay calculations~\cite{Lyth:1995ka,Asaka:1999xd,Jeong:2004hy}, we parametrize the two-body decay widths as
\begin{equation}
 \Gamma_S=C_S\frac{m_S^3}{32\pi s_0^2},\qquad\Gamma_\phi=C_\phi\frac{m_\phi^3}{32\pi v^2},
 \label{eq:widths}
\end{equation}
where the dimensionless coefficients $C_S$ and $C_\phi$ absorb the model-dependent open-channel multiplicities and mixing factors relative to the single-channel scale $m_X^3/(32\pi X_0^2)$. We take $C_S = C_\phi = 10$ as our baseline. From $T_{d,X} = [90/(\pi^2 g_*)]^{1/4}\sqrt{\Gamma_X \mpl}$, the characteristic decay temperatures scale as
\begin{equation}
\begin{aligned}
 T_{d,S}&\simeq 281\,{\rm TeV}\;\Big(\frac{C_S}{10}\Big)^{1/2}\Big(\frac{m_S}{3\,{\rm PeV}}\Big)^{3/2}\Big(\frac{5\times10^9\,{\rm TeV}}{s_0}\Big),\\
 T_{d,\phi}&\simeq 0.86\,{\rm TeV}\;\Big(\frac{C_\phi}{10}\Big)^{1/2}\Big(\frac{m_\phi}{1\,{\rm TeV}}\Big)^{3/2}\Big(\frac{10^7\,{\rm TeV}}{v}\Big).
\end{aligned}
 \label{eq:Td}
\end{equation}
Crucially, both decay temperatures are determined by the flaton masses and VEVs. In particular, $T_{d,\phi}$ varies inversely with $v$ and can exceed the typical $T_d \sim 0.1\,\mathrm{TeV}$ of single-flaton thermal inflation when the two stages share the modulus dilution.

\eq{eq:Td} highlights why the mass scale of $S$ matters between $\mathrm{TI}_1$ and $\mathrm{TI}_2$. If both $S$ and $\phi$ lie at the TeV scale while $s_0 \gg v$, the suppressed width $\Gamma_S \propto m_S^3/s_0^2$ delays $S$ decay so that $\phi$ is no longer thermally trapped, requiring rapid reheating with $r_1 > 0$ until $V_{0,\phi}$ dominates. Raising $m_S$ to the PeV scale allows the decay of $S$ to continuously feed the bath even at $r_1 = 0$, sustaining a $T \propto a^{-3/8}$ plasma throughout $\mathrm{MD}_S$ until $\mathrm{TI}_2$ begins.

\begin{figure}[!ht]
\centering
\includegraphics[width=0.85\textwidth]{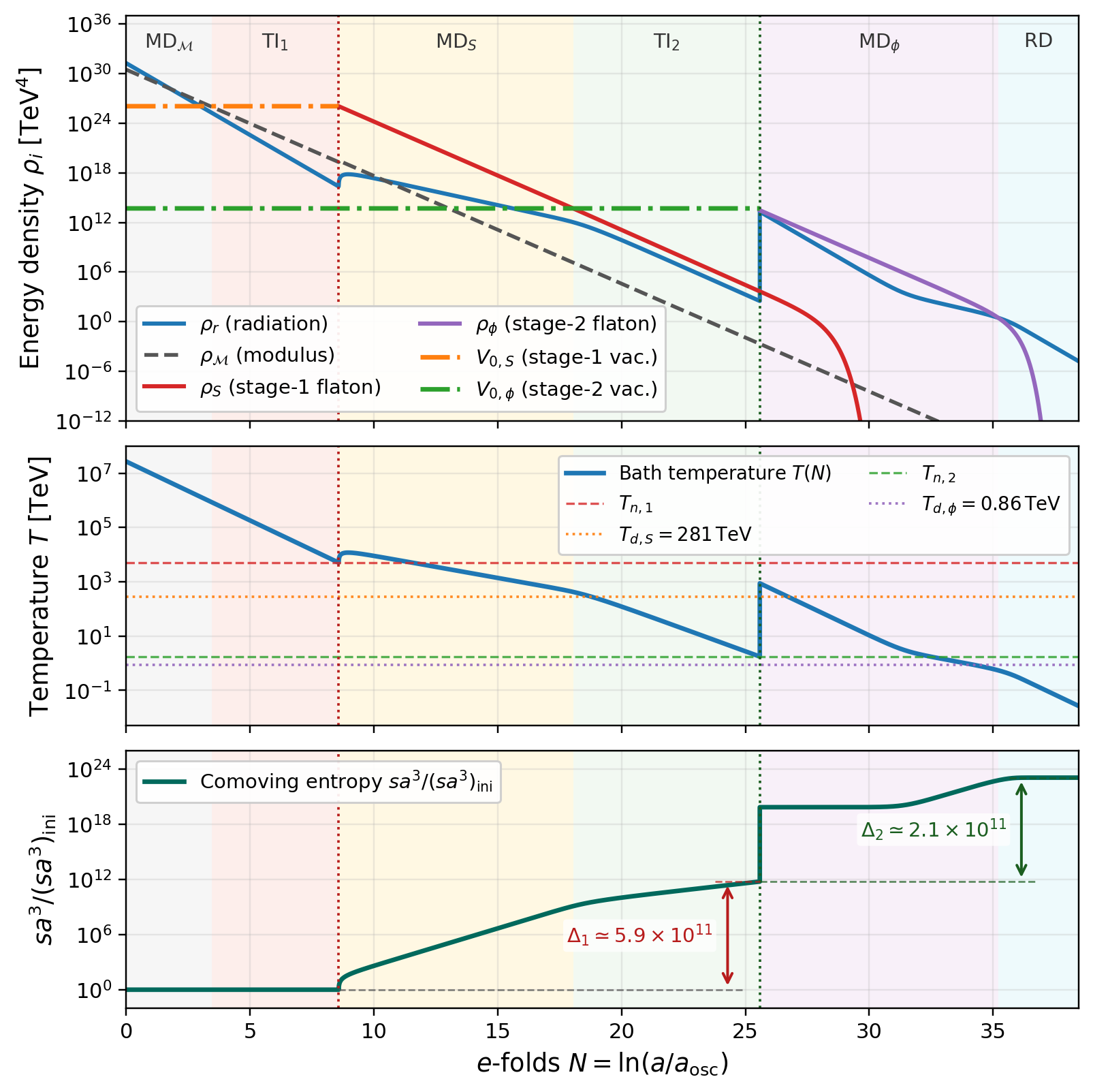}
\caption{Four-component Boltzmann evolution of \eq{eq:boltzmann} for benchmark P1 with $r_1 = 0$ and $C_S = C_\phi = 10$. Top: energy densities of radiation, the modulus, flatons $S$ and $\phi$, and false vacua $V_{0, S}$ and $V_{0, \phi}$. Middle: bath temperature $T(N)$, illustrating the $T \propto a^{-3/8}$ plasma during $\mathrm{MD}_S$ and slower $T \propto a^{-3/4}$ cooling during $\mathrm{TI}_2$. Bottom: normalized comoving entropy $s a^3 / (s a^3)_{\rm ini}$, showing continuous entropy release across $\mathrm{MD}_S$ and $\mathrm{TI}_2$, the rapid jump at $t_{c_2}$, and the subsequent increase through $\phi$ decay.}
\label{fig:history}
\end{figure}

We evolve \eq{eq:boltzmann} numerically in $N = \ln(a/a_{\rm osc})$ from $H = m_{\mathcal M}$ with $\rho_r = 3\mpl^2 m_{\mathcal M}^2$ and $\rho_{\mathcal M} = \tfrac12 m_{\mathcal M}^2 \Phi_{\rm osc}^2$ for $\Phi_{\rm osc} = \mpl$, stopping once $H < 10^{-3}\min(\Gamma_S, \Gamma_\phi)$. This initial condition assumes that primordial reheating completes before $H = m_{\mathcal M}$, giving a conservative upper bound on the initial modulus abundance $Y_{\mathcal M}^{\rm ini}$~\cite{Lyth:1995ka,Choi:2012ye}. \fref{fig:history} shows the resulting evolution for benchmark P1 of \tref{tab:p1} with $C_S = C_\phi = 10$ and $r_1 = 0$. The decay of $S$ keeps $T \gg T_{n,2}$ across $\mathrm{MD}_S$ and continues feeding the bath throughout $\mathrm{TI}_2$ because $\Gamma_S < H_{*,2}$. This slows the cooling to $T \propto a^{-3/4}$ with $-\dot T/(HT) \simeq 0.77$ at $t_{c_2}$, setting $\beta_{2,\rm eff}/H_{*,2} \simeq 703$ through \eq{eq:betarate}. Afterwards, $S$ finishes decaying during $\mathrm{MD}_\phi$ and $\phi$ reheats the Universe at $T_{d,\phi}$.

The bottom panel of \fref{fig:history} tracks the normalized comoving entropy $s a^3 / (s a^3)_{\rm ini} = (T/T_{\rm ini})^3 e^{3N}$, where $s = \tfrac43 A T^3$ and $a = a_{\rm osc} e^N$. The entropy dilution factors across the two stages are
\begin{equation}
 \Delta_1 \equiv \frac{(s a^3)|_{t_{c_2}^-}}{(s a^3)|_{t_{c_1}^-}},\qquad
 \Delta_2 \equiv \frac{(s a^3)|_{t_{\rm end}}}{(s a^3)|_{t_{c_2}^-}},
 \label{eq:Delta12}
\end{equation}
where $t_{\rm end}$ denotes the final radiation-dominated era after $\phi$ decay. At benchmark P1, continuous decay of $S$ across $\mathrm{MD}_S$ and $\mathrm{TI}_2$ gives $\Delta_1 \simeq 5.9\times 10^{11}$, while $\Delta_2 \simeq 2.1\times 10^{11}$.

\subsection{Dilution of cosmological moduli}\label{sec:moduli}
The cosmological moduli problem is governed by the final yield $Y_{\mathcal M} \equiv n_{\mathcal M}/s = \rho_{\mathcal M}/(m_{\mathcal M} s)$ and the modulus lifetime~\cite{Lyth:1995ka,Asaka:1999xd,Choi:2012ye}. In double thermal inflation, a fixed lower bound on $N_1 + N_2$ alone is insufficient because both the entropy released by flaton decays and secondary modulus regeneration at each exit determine the final abundance. At benchmark P1, the entropy factors $\Delta_1$ and $\Delta_2$ obtained above suppress the primordial abundance by more than twenty-three orders of magnitude.

During each vacuum-dominated era, a model-dependent gravitational coupling to the vacuum energy, $\delta V \simeq c_i V_i \mathcal M / \mpl$~\cite{Lyth:1995ka,Asaka:1999xd,Choi:2012ye}, with $V_1 = V_{0,S}$ and $V_2 = V_{0,\phi}$ adds a linear term to the modulus potential $\tfrac12 m_{\mathcal M}^2 \mathcal M^2$ and shifts its minimum by $\delta\mathcal M_i = -c_i V_i / (m_{\mathcal M}^2 \mpl)$. When a relativistic bubble wall removes $V_i$ locally on a microscopic timescale $(\gamma m_X)^{-1} \ll m_{\mathcal M}^{-1}$, the minimum snaps back to zero and excites secondary modulus oscillations with energy density $\Delta\rho_{\mathcal M,i} = \tfrac12 m_{\mathcal M}^2 (\delta\mathcal M_i)^2 = c_i^2 V_i^2 / (2 m_{\mathcal M}^2 \mpl^2)$. Normalizing by $m_{\mathcal M} s(T_{n,i})$ yields the freshly injected abundance prior to entropy release,
\begin{equation}
 Y_{\mathcal M,{\rm kick},i}\sim\frac{c_i^2V_i^2}{2m_{\mathcal M}^3\mpl^2 s(T_{n,i})}.
 \label{eq:kick}
\end{equation}
We adopt $c_1 = c_2 = 0.1$ as our baseline coupling.

Because the comoving modulus number density $n_{\mathcal M} a^3$ is conserved before decay, each contribution to $Y_{\mathcal M} = (n_{\mathcal M} a^3)/(s a^3)$ is diluted by all subsequent entropy release. The final abundance is thus
\begin{equation}
 Y_{\mathcal M}^{\rm final}\simeq\frac{Y_{\mathcal M}^{\rm ini}+Y_{\mathcal M,{\rm kick},1}}{\Delta_1\Delta_2}+\frac{Y_{\mathcal M,{\rm kick},2}}{\Delta_2},
 \label{eq:Yfinal}
\end{equation}
where $Y_{\mathcal M}^{\rm ini}$ is the primordial yield, and we neglect direct modulus production from flaton decays $\phi \to \mathcal M\mathcal M$, which is kinematically forbidden for $m_\phi < 2m_{\mathcal M}$ or otherwise Planck suppressed.

A $1\,\mathrm{TeV}$ modulus with Planck-suppressed couplings decays at $\tau_{\mathcal M} \sim 4\pi\mpl^2/m_{\mathcal M}^3 \sim 5\times10^4\,\mathrm{s}$, where hadronic BBN bounds are most stringent~\cite{Kawasaki:2017bqm}. We adopt $Y_{\rm max} = 10^{-16}$ as our baseline constraint and also display $10^{-15}$ and $10^{-17}$ contours for reference. Imposing this bound on \eq{eq:Yfinal} sets both lower and upper limits on the first-stage parameters. Insufficient dilution of $Y_{\mathcal M}^{\rm ini}$ bounds $s_0$ from below, whereas the Stage-1 kick in \eq{eq:kick} grows rapidly with $V_{0,S}^2 \propto m_S^4 s_0^4$ and bounds both $s_0$ and $m_S$ from above. At benchmark P1 the two contributions are comparable, giving $Y_{\mathcal M}^{\rm final} = 4.3\times10^{-17}$.

\subsection{Bubble walls and energy partition}\label{sec:walls}
The energy partition at each exit determines both the post-transition expansion history and the gravitational-wave sources. It is governed by the balance between the vacuum driving pressure and plasma friction on the expanding bubble walls. At the first exit, the large VEV $s_0$ places the walls deep in the runaway limit, so nearly all of $V_{0,S}$ remains in the scalar walls with negligible transfer into rapid radiation, consistent with $r_1 = 0$ in \eq{eq:reheat1}, while first-stage gravitational waves are also diluted by $\mathrm{TI}_2$. At the second exit, however, the lower VEV $v$ brings the walls into an intermediate regime where plasma friction competes directly with $V_{0,\phi}$. This fixes an order-unity wall fraction $\kappa_\phi$ in \eq{eq:partition2}, which controls both the duration of $\mathrm{MD}_\phi$ and the observable gravitational-wave signal.

We model a spherical relativistic wall of radius $R$, constant effective tension $\sigma$, and Lorentz factor $\gamma$ for $R \ll H^{-1}$~\cite{Ellis:2019oqb},
\begin{equation}
 E_{\rm wall}=4\pi R^2\sigma\gamma,\qquad\frac{dE_{\rm wall}}{dR}=4\pi R^2[\Delta V-P_{\rm fric}(\gamma)],\qquad\kappa_\phi(R)=\frac{3\sigma\gamma}{R\Delta V},
 \label{eq:wall}
\end{equation}
where $\Delta V$ is the released vacuum energy density, $P_{\rm fric}(\gamma)$ is the plasma friction pressure opposing wall expansion, and $\kappa_\phi$ is the fraction of released vacuum energy stored in the scalar wall. Because the trapping states acquire large masses $\Delta m \simeq \lambda X_0/\sqrt2 \gg \gamma T$ inside the bubble, incident particles reflect elastically~\cite{Chway:2019kft,Baker:2019ndr}, rather than transmitting as in standard weak-scale transitions~\cite{Bodeker:2009qy,Bodeker:2017cim,Gouttenoire:2021kjv}. In the opaque-wall limit where all coupled trapping states reflect elastically, the friction pressure is~\cite{Chway:2019kft}
\begin{equation}
 P_{\rm fric}(\gamma) = b\gamma^2,\qquad b = \frac{8}{3}\left(\frac{\pi^2}{30} n_c T^4\right),
 \label{eq:Pfric}
\end{equation}
with $n_c = n_B + \tfrac78 n_F = 37.5$. The wall stops accelerating when friction balances the vacuum pressure at $P_{\rm fric}(\gamma_{\rm eq}) = \Delta V$, which defines the terminal Lorentz factor $\gamma_{\rm eq} = \sqrt{\Delta V/b}$. Combining \eqs{eq:wall}{eq:Pfric} yields the wall equation of motion,
\begin{equation}
 \sigma\frac{d\gamma}{dR} + \frac{2\sigma\gamma}{R} = \Delta V\left(1 - \frac{\gamma^2}{\gamma_{\rm eq}^2}\right).
 \label{eq:wall_eom}
\end{equation}
Introducing the acceleration scale $R_{\rm acc} = 3\sigma\gamma_{\rm eq}/\Delta V$ and the dimensionless radius $x = R/R_{\rm acc}$, \eq{eq:wall_eom} has the exact solution
\begin{equation}
 \frac{\gamma}{\gamma_{\rm eq}}=\coth(3x)-\frac{1}{3x},\qquad\kappa_\phi=\frac1x\Big[\coth(3x)-\frac1{3x}\Big],
 \label{eq:kappa}
\end{equation}
interpolating between runaway acceleration $\kappa_\phi \simeq 1 - 3x^2/5$ for $x \ll 1$ and terminal-boost saturation $\kappa_\phi \simeq 1/x$ for $x \gg 1$. Using the tree-level wall tension $\sigma = \int_0^{X_0}\sqrt{2V_{\rm tree}}\,dX = \tfrac23 m_X X_0^2$, we evaluate \eq{eq:kappa} at the mean collision radius $R = R_{\rm coll} = (8\pi)^{1/3}/\beta_i$~\cite{Caprini:2019egz}.

\begin{figure}[!ht]
\centering
\includegraphics[width=0.76\textwidth]{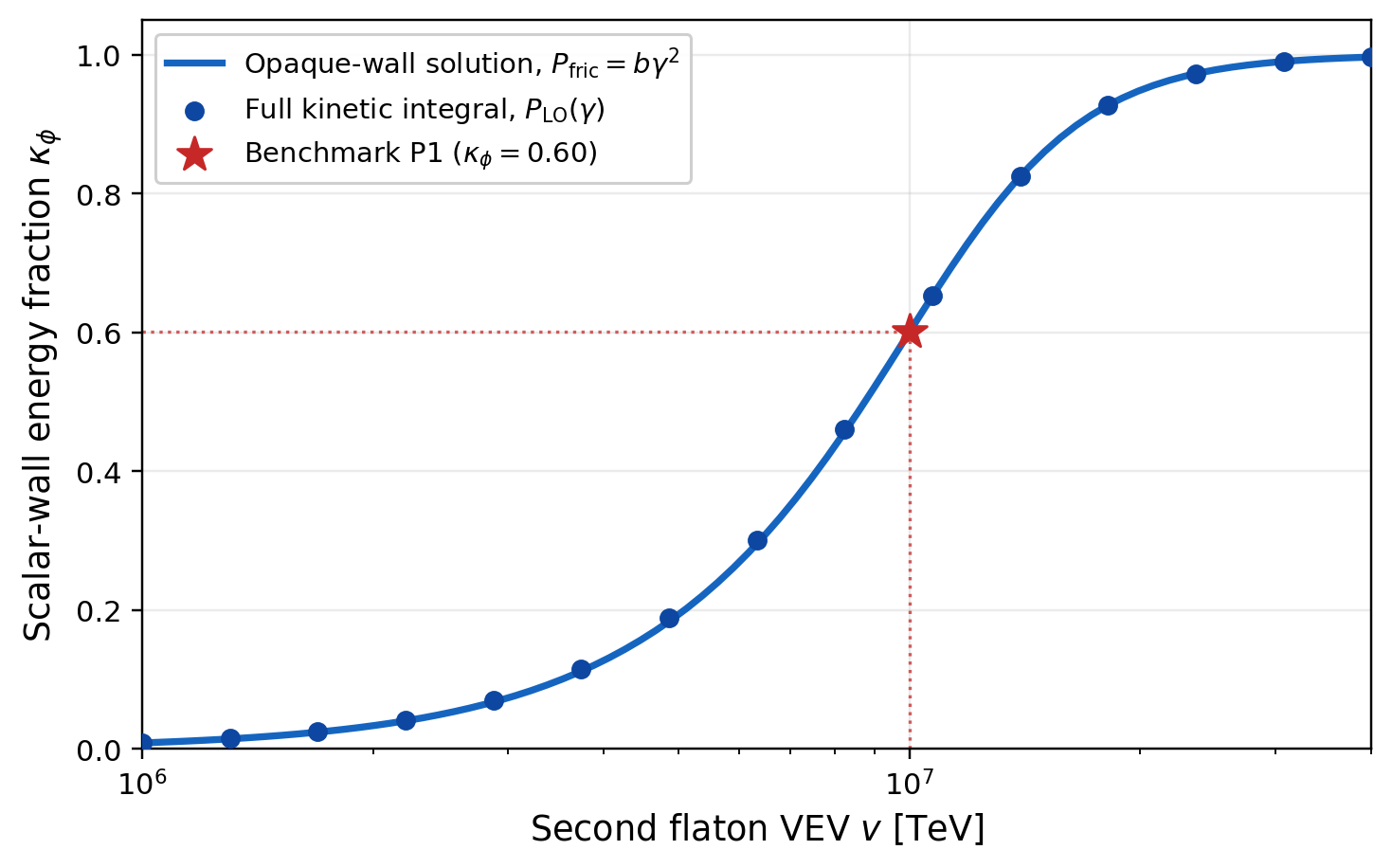}
\caption{Stage-2 scalar-wall energy fraction $\kappa_\phi(v)$ for $m_\phi = 1\,\mathrm{TeV}$. \lsolid{colS2}: analytic opaque-wall solution \eq{eq:kappa}. {\color{colS2}$\bullet$}: full kinetic integral \eq{eq:P_partial}. {\color{colS1}$\bigstar$}: benchmark P1 at $v = 10^7\,\mathrm{TeV}$ with $\kappa_\phi = 0.60$.}
\label{fig:wall}
\end{figure}

To test the opaque-wall approximation against high-momentum particles with $p_z' > \Delta m$ that pass through the wall, we also integrate \eq{eq:wall} using the full leading-order kinetic pressure over Bose--Einstein and Fermi--Dirac distributions~\cite{Bodeker:2009qy,Gouttenoire:2021kjv},
\begin{equation}
\begin{aligned}
 P_{\rm LO}(\gamma) &= P_{\rm refl}(\gamma) + P_{\rm trans}(\gamma)\\
 &= \frac{\gamma^2 T^4}{4\pi^2} \sum_{i=B,F} n_i \int_0^\infty dy\, y f_i(y)
 \left[\frac{2 s_{\rm ref}^3}{3y} + \frac{(s_{\rm hi}^3 - u_c^3) - (s_{\rm hi}^2 - u_c^2)^{3/2}}{3y}\right],
\end{aligned}
 \label{eq:P_partial}
\end{equation}
where $y = p/T$, $f_{B,F}(y) = (e^y \mp 1)^{-1}$, $u_c \equiv \Delta m/(\gamma T)$, $s_{\rm ref} = \min(2y, u_c)$, and $s_{\rm hi} = \max(2y, u_c)$. \eq{eq:P_partial} reduces to $b\gamma^2$ for $u_c \gg 1$ and to the leading-order transmitted pressure~\cite{Bodeker:2009qy} for $u_c \ll 1$. As shown in \fref{fig:wall}, the full kinetic integral closely matches the analytic opaque solution \eq{eq:kappa} across the entire parameter range of interest.

Because $x \propto m_X/X_0^2$, the two transitions lie in opposite regimes. At Stage 1, the large VEV $s_0 \sim 10^9$--$10^{10}\,\mathrm{TeV}$ puts the walls deep in the runaway limit with $1 - \kappa_S \lesssim 10^{-4}$, leaving almost all of $V_{0, S}$ in scalar walls. At Stage 2, \fref{fig:wall} shows that $\kappa_\phi$ increases smoothly from near zero at $v \lesssim 3\times10^6\,\mathrm{TeV}$ to near unity at $v \gtrsim 2\times10^7\,\mathrm{TeV}$, giving $\kappa_\phi = 0.60$ at benchmark P1.

After Stage-2 bubble collisions, the scalar-wall energy $\kappa_\phi V_{0, \phi}$ turns into nonrelativistic $\phi$ oscillations that later decay at rate $\Gamma_\phi$. Meanwhile, the reflected particles become heavy with masses $\lambda v/\sqrt2$ in the broken phase and decay rapidly into light states, producing the rapid radiation term in \eq{eq:partition2}. Thus, the same wall dynamics determines both the post-transition expansion history and the gravitational-wave sources.

At Stage 1, runaway walls transfer almost no energy to the bath by reflection, with $1 - \kappa_S \lesssim 10^{-4}$ for a PeV first flaton. Without invoking non-perturbative rapid reheating from wall collisions, we therefore adopt $r_1 = 0$ as our baseline.

\subsection{Gravitational wave spectrum and detectability}\label{sec:gw}
Because gravitational waves produced at the first exit are heavily diluted during $\mathrm{MD}_S$ and $\mathrm{TI}_2$, the observable signal comes from the second exit. This second-exit GW signal has two contributions, collisions of scalar bubble walls and shells of ultra-relativistic reflected particles, which carry energy fractions $\kappa_\phi$ and $1-\kappa_\phi$. Because no dedicated simulation exists for reflected-particle shells, we model their contribution with the relativistic bulk-flow model for thin relativistic shells~\cite{Konstandin:2017sat,Lewicki:2020jiv}. Combining the strongly supercooled spectral fits of  \cite{Lewicki:2020jiv} with the energy-budget and post-transition redshifting prescription of  \cite{Ellis:2019oqb}, we write the present-day GW spectrum as
\begin{align}
 h^2\Omega_{\rm GW}(f)&=1.67\times10^{-5}\Big(\frac{100}{g_*}\Big)^{1/3}\Big(\frac{H_{*,2}}{\beta_{2,\rm eff}}\Big)^2\Big(\frac{V_{0, \phi}}{\rho_{\rm tot}(a_{c_2})}\Big)^2\mathcal D_2\,\frac{\kappa_\phi^2\mathcal S_{\rm wall}(\omega)+(1-\kappa_\phi)^2\mathcal S_{\rm bf}(\omega)}{1+(H_{*,2}/\omega)^2}, \label{eq:GW}\\
 \mathcal S(\omega)&=A\frac{(a+b)^c}{[b(\omega/\bar\omega)^{-a/c}+a(\omega/\bar\omega)^{b/c}]^c},\qquad\omega=2\pi f\,\frac{a_0}{a_{c_2}}, \label{eq:Sshape}
\end{align}
where $\rho_{\rm tot}(a_{c_2})$ is the total energy density at the second exit, and $\mathcal S_{\rm wall}(\omega)$ and $\mathcal S_{\rm bf}(\omega)$ share the broken power-law form $\mathcal S(\omega)$ with the respective fit parameters listed in \tref{tab:gw_fit}. The two contributions are weighted by $\kappa_\phi^2$ and $(1-\kappa_\phi)^2$ in analogy with \cite{Ellis:2019oqb}. The dilution factor
\begin{equation}
\begin{aligned}
 \mathcal D_2&=\frac{\rho_{\rm tot}(a_{c_2})a_{c_2}^4}{\rho_r(a_{\rm end})a_{\rm end}^4}\simeq 0.92\,\kappa_\phi^{-4/3}\Big(\frac{\rho_r(T_{d,\phi})}{V_{0,\phi}}\Big)^{1/3}\\
 &\simeq 6.5\times10^{-5}\,\kappa_\phi^{-4/3}\Big(\frac{C_\phi}{10}\Big)^{2/3}\Big(\frac{m_\phi}{1\,{\rm TeV}}\Big)^{4/3}\Big(\frac{10^7\,{\rm TeV}}{v}\Big)^2
\end{aligned}
 \label{eq:D2}
\end{equation}
accounts for the additional redshifting during the post-transition $\mathrm{MD}_\phi$ era, where the scaling form uses $V_{0,\phi} \simeq \rho_{\rm tot}(a_{c_2})$ and $\rho_r(T_{d,\phi}) = 3\mpl^2\Gamma_\phi^2$ from \eqs{eq:widths}{eq:Td}. Substituting \eq{eq:D2} into \eq{eq:GW} shows the parametric scaling of the spectrum and the scalar-wall peak frequency,
\begin{align}
 h^2\Omega_{\rm GW}(f)&\simeq 2.2\times10^{-15}\Big(\frac{100}{g_*}\Big)^{1/3}\Big(\frac{700}{\beta_{2,\rm eff}/H_{*,2}}\Big)^2\Big(\frac{C_\phi}{10}\Big)^{2/3}\Big(\frac{m_\phi}{1\,{\rm TeV}}\Big)^{4/3}\Big(\frac{10^7\,{\rm TeV}}{v}\Big)^2\nonumber\\
 &\quad\times\frac{\kappa_\phi^{2/3}\mathcal S_{\rm wall}(\omega)+\kappa_\phi^{-4/3}(1-\kappa_\phi)^2\mathcal S_{\rm bf}(\omega)}{1+(H_{*,2}/\omega)^2}, \label{eq:GW_scale}\\
 f_{\rm peak}^{\rm wall}&\simeq 1.44\,{\rm Hz}\;\kappa_\phi^{-1/3}\Big(\frac{100}{g_*}\Big)^{1/12}\Big(\frac{\beta_{2,\rm eff}/H_{*,2}}{700}\Big)\Big(\frac{C_\phi}{10}\Big)^{1/6}\Big(\frac{m_\phi}{1\,{\rm TeV}}\Big)^{5/6}, \label{eq:fpeak_scale}
\end{align}
while the reflected-shell component peaks lower in frequency by a factor of $0.71$ for the same parameters. In our numerical results, both $\mathcal D_2$ and the frequency redshift $a_{c_2}/a_0$ are obtained directly from the Boltzmann evolution \eq{eq:boltzmann}.

\begin{table}[!hb]
\caption{Spectral fit parameters for $\mathcal S_{\rm wall}(\omega)$ and $\mathcal S_{\rm bf}(\omega)$ in \eq{eq:Sshape} from  \cite{Lewicki:2020jiv}, using the $U(1)$-symmetric complex-scalar fit for the flaton walls (which additionally includes a low-frequency break to slope $0.93$ below $\omega_d/\beta = 0.13$).}
\label{tab:gw_fit}
\begin{ruledtabular}
\begin{tabular}{lccccc}
Source & $100\,A$ & $\bar\omega/\beta$ & $a$ & $b$ & $c$\\\hline
Scalar walls ($\mathcal S_{\rm wall}$) & $3.63$ & $0.81$ & $2.54$ & $2.24$ & $2.30$\\
Relativistic bulk flow ($\mathcal S_{\rm bf}$) & $4.32$ & $0.56$ & $1.05$ & $2.10$ & $1.16$\\
\end{tabular}
\end{ruledtabular}
\end{table}

\begin{figure}[!ht]
\centering
\includegraphics[width=0.98\textwidth]{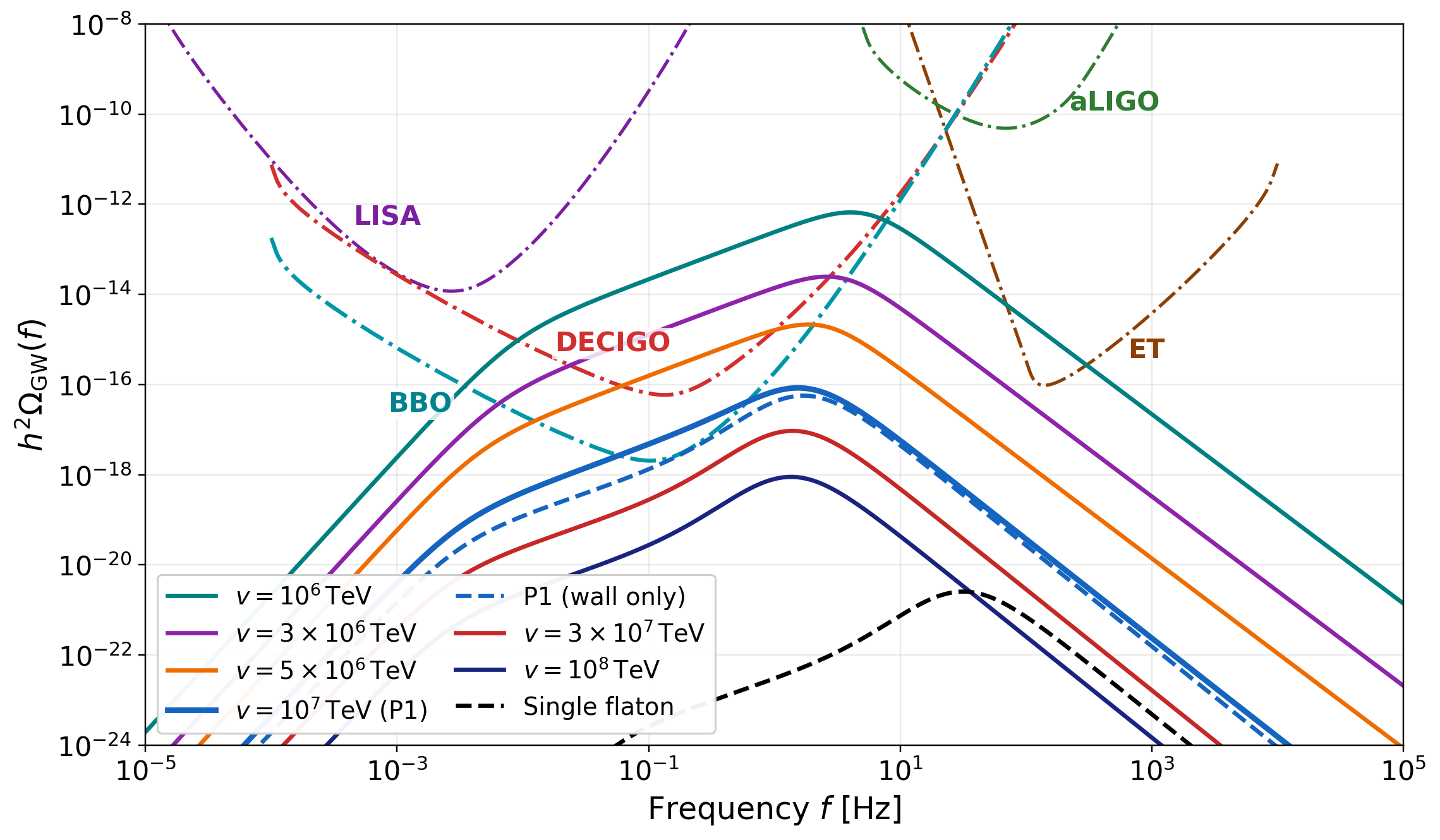}
\caption{Stage-2 GW spectra vs $v$ for the PeV baseline ($m_S = 3\,\mathrm{PeV}$, $s_0 = 5\times10^9\,\mathrm{TeV}$, $r_1 = 0$, $C_S = C_\phi = 10$) with physical $T_{d,\phi}(v)$ and $\kappa_\phi(v)$. Solid curves show the total signal, the blue dashed curve shows the scalar-wall component at benchmark P1, and the black dashed curve shows a single-flaton reference ($V_{0, S} = 2.5\times10^{23}\,\mathrm{TeV}^4$, $T_d = 0.1\,\mathrm{TeV}$). Detector curves show LISA, ET, aLIGO, and 4-year $\mathrm{SNR}=10$ power-law-integrated (PLI) sensitivities for BBO and DECIGO.}
\label{fig:gw_vscan}
\end{figure}

\fref{fig:gw_vscan} shows the Stage-2 GW spectra for $v = 10^6$--$10^8\,\mathrm{TeV}$ in our PeV baseline. At smaller $v$, a smaller $\kappa_\phi$ and larger $T_{d,\phi}$ shorten $\mathrm{MD}_\phi$ and raise the peak from reflected shells. Once $\kappa_\phi$ approaches unity for $v \gtrsim 10^7\,\mathrm{TeV}$, the opposite scalings $T_{d,\phi} \propto v^{-1}$ and $V_{0, \phi}^{1/6} \propto v^{1/3}$ cancel in the redshifted peak frequency. As a result, $f_{\rm peak}$ stays near $1.4$--$1.7\,\mathrm{Hz}$ almost independently of $v$, while the peak amplitude falls as $v^{-2}$.

We evaluate the detectability of Stage-2 GWs using the 4-year optimal signal-to-noise ratio~\cite{Thrane:2013oya},
\begin{equation}
 {\rm SNR}^2=2T_{\rm obs}\int df\Big[\frac{h^2\Omega_{\rm GW}(f)}{h^2\Omega_n(f)}\Big]^2,\qquad h^2\Omega_n(f)=\frac{2\pi^2}{3H_{100}^2}f^3S_n(f),
 \label{eq:snr}
\end{equation}
with observation time $T_{\rm obs} = 4\,\mathrm{yr}$, the BBO and DECIGO noise curves~\cite{Yagi:2011wg}, and a threshold ${\rm SNR} = 10$. Because the GW efficiency of reflected shells still awaits 3D simulations, we quote both the scalar-wall and total SNRs throughout.

\begin{figure}[!ht]
\centering
\includegraphics[width=0.80\textwidth]{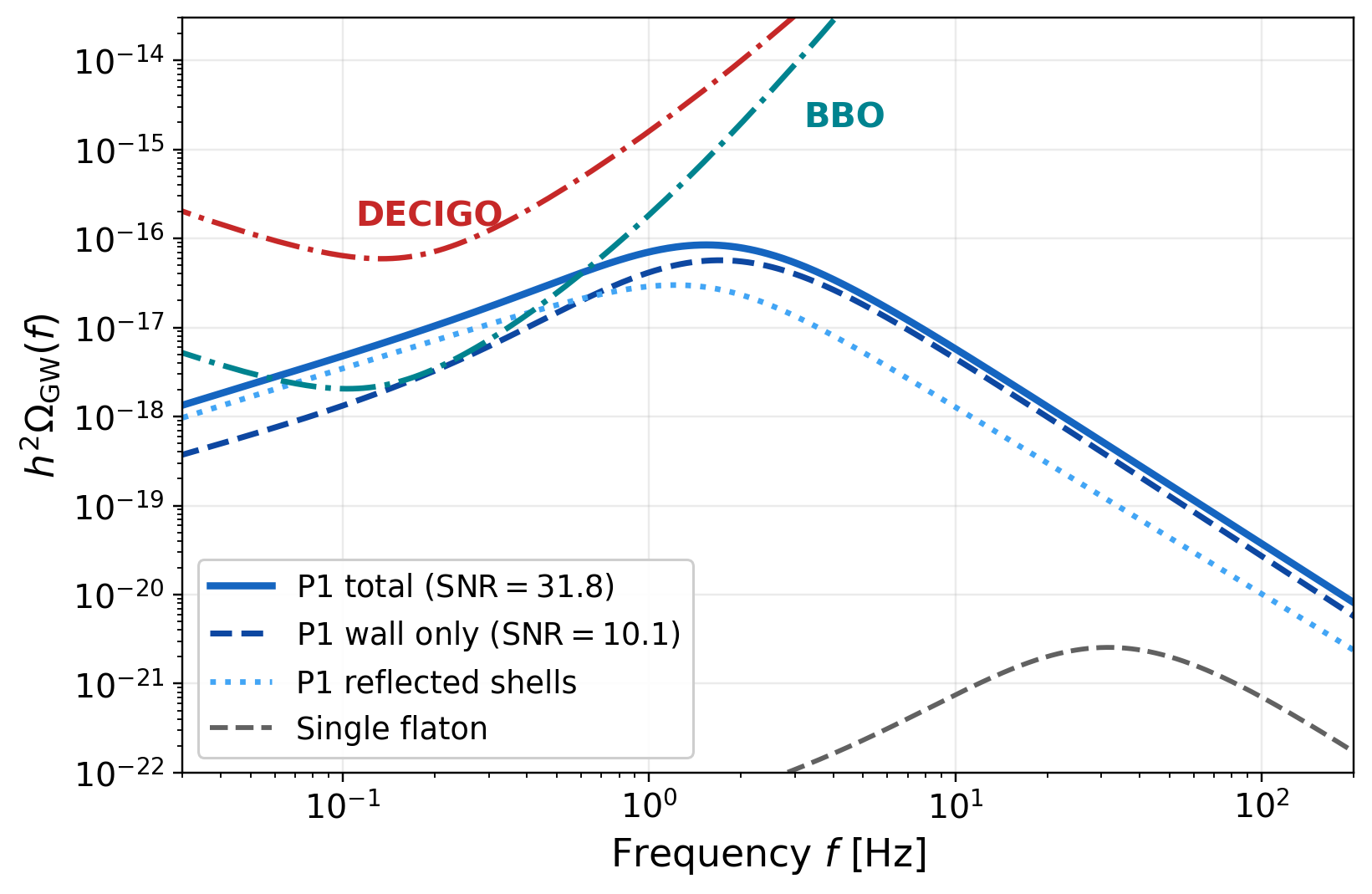}
\caption{Hz-band GW decomposition at benchmark P1, separating the scalar-wall component, reflected shells, and their sum, together with the single-flaton reference and the 4-year $\mathrm{SNR}=10$ PLI curves for BBO and DECIGO.}
\label{fig:gw_bench}
\end{figure}

\fref{fig:gw_bench} shows the Hz-band decomposition for benchmark P1, where $\kappa_\phi = 0.60$. The scalar-wall contribution alone peaks at $h^2\Omega_{\rm peak}^{\rm wall} = 5.7\times10^{-17}$ near $1.71\,\mathrm{Hz}$ and reaches ${\rm SNR}_{\rm BBO}^{\rm wall} = 10.1$, keeping the signal within BBO reach even if reflected shells emit negligibly. Including the reflected-shell component raises the peak to $8.4\times10^{-17}$ near $1.54\,\mathrm{Hz}$, giving ${\rm SNR}_{\rm BBO} = 31.8$ and ${\rm SNR}_{\rm DECIGO} = 1.5$.

By contrast, subhorizon GWs from the first exit redshift as $a^{-4}$ through both $\mathrm{MD}_S$ and $\mathrm{TI}_2$,
\begin{equation}
 \frac{\Omega^{(1)}_{\rm peak}}{\Omega^{(2)}_{\rm peak}}\simeq\frac{\kappa_S^2}{\kappa_\phi^2}\Big(\frac{\beta_{2,\rm eff}/H_{*,2}}{\beta_1/H_{*,1}}\Big)^2\frac{V_{0,S}}{V_{0,\phi}}\Big(\frac{a_{c_1}}{a_{c_2}}\Big)^4,
 \label{eq:remnant}
\end{equation}
suppressing the first-stage remnant to $h^2\Omega^{(1)}_{\rm peak} \lesssim 10^{-33}$ near $0.1\,\mathrm{Hz}$ at P1. Any observable signal therefore comes purely from the second exit.

\section{Viable parameter space and UV realization}\label{sec:viability}

\subsection{Joint constraints and the PeV mass window}
\begin{figure}[!ht]
\centering
\includegraphics[width=\textwidth]{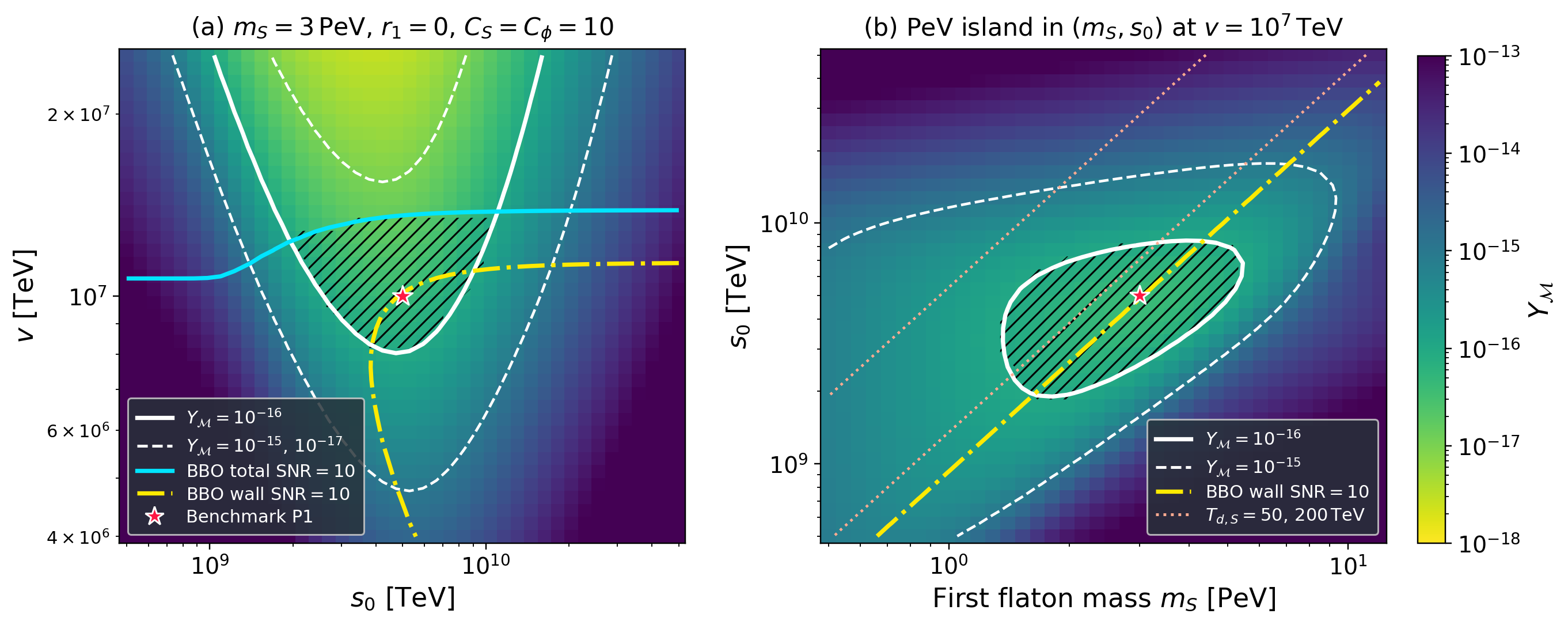}
\caption{Joint modulus and BBO GW constraints for $C_S = C_\phi = 10$ and $r_1 = 0$. The color map shows $Y_{\mathcal M}$, and the hatched regions satisfy $Y_{\mathcal M} < 10^{-16}$ with total BBO ${\rm SNR} \ge 10$ in (a)~the $(s_0, v)$ plane at $m_S = 3\,\mathrm{PeV}$ and (b)~the $(m_S, s_0)$ plane at $v = 10^7\,\mathrm{TeV}$, where scalar-wall ${\rm SNR} \ge 10$ holds to the left of the yellow curve.}
\label{fig:joint}
\end{figure}

In this section, we determine the parameter space of double thermal inflation allowed by cosmological modulus dilution and BBO GW detectability, adopting our baseline $r_1 = 0$ unless stated otherwise. \fref{fig:joint}(a) shows these joint constraints in the $(s_0, v)$ plane for $m_S = 3\,\mathrm{PeV}$ and $C_S = C_\phi = 10$. The BBN bound $Y_{\mathcal M} < 10^{-16}$ selects a V-shaped allowed region bounded on the left by insufficient primordial dilution and on the right by the Stage-1 modulus kick, which grows as $s_0^4$. At the same time, BBO detectability places an upper bound on $v$, since a smaller $T_{d,\phi} \propto v^{-1}$ lengthens $\mathrm{MD}_\phi$ and suppresses the GW signal. Together, these requirements define the allowed window
\begin{equation}
\begin{aligned}
 s_0&\in[2.2\times10^9,1.0\times10^{10}]\,{\rm TeV}, & \quad v&\in[8.4\times10^6,1.3\times10^7]\,{\rm TeV} & \;&(\text{total }{\rm SNR}\ge10),\\
 s_0&\in[4.2\times10^9,8.3\times10^9]\,{\rm TeV}, & \quad v&\in[8.4\times10^6,1.08\times10^7]\,{\rm TeV} & \;&(\text{wall-only }{\rm SNR}\ge10).
\end{aligned}
 \label{eq:window}
\end{equation}
A viable region remains even for $C_S = C_\phi = 1$. For example, $s_0 = 3\times10^9\,\mathrm{TeV}$ and $v = 9.4\times10^6\,\mathrm{TeV}$ at $m_S = 3\,\mathrm{PeV}$ yield $Y_{\mathcal M}^{\rm final} = 8.5\times10^{-17}$ and a total BBO ${\rm SNR}$ of $15.2$.

Next, we scan $m_S$ in the $(m_S, s_0)$ plane at $v = 10^7\,\mathrm{TeV}$, as shown in \fref{fig:joint}(b). The joint constraints isolate a closed allowed island spanning
\begin{equation}
 m_S\in[1.4,\;5.1]\,{\rm PeV}\quad(\text{total }{\rm SNR}\ge10),\qquad
 m_S\in[1.4,\;3.9]\,{\rm PeV}\quad(\text{wall-only }{\rm SNR}\ge10).
 \label{eq:mS_island}
\end{equation}
Below $m_S \simeq 1.4\,\mathrm{PeV}$, the decay temperature $T_{d,S} \propto m_S^{3/2}/s_0$ becomes too low to sustain enough second-stage e-folds $N_2$ for modulus dilution. Above $m_S \simeq 5.1\,\mathrm{PeV}$, the higher nucleation temperature $T_{n,1} \propto m_S$ shortens $N_1$, while the Stage-1 modulus kick grows as $m_S^4 s_0^4$ and violates $Y_{\mathcal M} < 10^{-16}$. The PeV mass scale is therefore selected naturally by the combined requirements of the decay of $S$, modulus dilution, and BBO detectability.

\subsection{Sequestered LVS realization}\label{sec:lvs}
The cosmological constraints above select a PeV-scale first flaton alongside a TeV-scale second flaton and a $1\,\mathrm{TeV}$ modulus. This raises two UV questions, namely why a $1\,\mathrm{TeV}$ modulus survives when supersymmetry breaking lies at the PeV scale, and how the hierarchy $m_S/m_\phi \sim 10^3$ can coexist with TeV-scale visible supersymmetry. Both features arise naturally in sequestered Large Volume Scenario (LVS) compactifications~\cite{Balasubramanian:2005zx,Blumenhagen:2009gk,Aparicio:2014wxa,Choi:2012ye}. For an exponentially large Calabi--Yau volume $\mathcal V \gg 1$ and flux superpotential $W_0$, the gravitino mass, the lightest volume modulus $\phi_b$, and the Kaluza--Klein scale obey~\cite{Choi:2012ye}
\begin{equation}
 m_{3/2}\sim\frac{W_0\mpl}{\mathcal V},\qquad
 m_b\sim\frac{m_{3/2}}{\sqrt{\mathcal V\ln(\mpl/m_{3/2})}},\qquad
 M_{\rm KK}\sim\frac{\mpl}{\mathcal V^{2/3}}.
 \label{eq:lvs_scales}
\end{equation}
For $\mathcal V \sim 10^6$ and $W_0 \sim (2\text{--}3)\times 10^{-6}$, these relations yield $m_{3/2} \sim 5$--$7\,\mathrm{PeV}$ together with $m_b \simeq 1\,\mathrm{TeV}$. An unsequestered first flaton $S$ feels supersymmetry breaking directly at $m_S \sim m_{3/2} \sim \text{few}\,\mathrm{PeV}$. By contrast, local geometric sequestering of the visible sector and $\phi$ suppresses their scalar soft masses by $\mathcal V^{-1/2}$ down to the TeV scale, giving $m_\phi, m_0 \sim m_{3/2}/\sqrt{\mathcal V} \sim \text{few}\,\mathrm{TeV}$~\cite{Blumenhagen:2009gk,Aparicio:2014wxa}. This regime also keeps the Kaluza--Klein scale at $M_{\rm KK} \sim 2\times 10^{14}\,\mathrm{GeV} \gg s_0 \simeq 5\times 10^{12}\,\mathrm{GeV}$, so the four-dimensional effective theory remains valid. On the other hand, obtaining $m_b \simeq 1\,\mathrm{TeV}$ with $W_0 \sim \mathcal O(1)$ would require $\mathcal V \sim 10^{10}$ and push $M_{\rm KK}$ below $s_0$.

Several consistency checks support this embedding. First, unlike lighter LVS moduli with $m_b < 2m_h$, a $1\,\mathrm{TeV}$ volume modulus can decay into Higgs pairs $\phi_b \to hh$ via the Giudice--Masiero coupling alongside the volume-axion channel $\phi_b \to a_b a_b$~\cite{Cicoli:2012aq,Higaki:2012ar}. This gives a lifetime $\tau_b \sim (1\text{--}3)\times 10^5\,\mathrm{s}$ and hadronic BBN bounds matching our baseline $Y_{\rm max} = 10^{-16}$. Diluting $Y_{\phi_b}$ below $10^{-16}$ also eliminates the LVS volume-axion dark-radiation excess at the same time. Second, the first-stage Hubble rate $H_{*,1} = m_S s_0/(\sqrt{6}\mpl) \simeq 2.5\,\mathrm{GeV}$ lies far below $m_b$, so the first thermal inflation stage does not destabilize the volume-modulus barrier. Raising the modulus coupling to the representative LVS value $c_{1,2} = 1/3$~\cite{Choi:2012ye} still leaves a viable window. For instance, $m_S = 2\,\mathrm{PeV}$, $s_0 = 3\times10^9\,\mathrm{TeV}$, and $v = 10^7\,\mathrm{TeV}$ give $Y_{\mathcal M} = 8.9\times10^{-17}$ with total BBO ${\rm SNR} = 32$ and scalar-wall ${\rm SNR} = 10$. Third, the PeV gravitino decays well before BBN with lifetime $\tau_{3/2} \sim 10^{-7}$--$10^{-6}\,\mathrm{s}$, direct $\phi \to \phi_b\phi_b$ decays are kinematically forbidden for $m_\phi < 2m_b$, and the small $S$ decay couplings of order $m_S/s_0 \sim 10^{-6}$ induce negligible radiative corrections in the TeV sector.

A complete string construction lies beyond our phenomenological scope and would still require three ingredients. First, the flux superpotential must be tuned to $W_0 \sim \text{few}\times 10^{-6}$. Second, gaugino masses must lie near the TeV scale. Because the approximate no-scale structure of LVS suppresses anomaly-mediated gaugino masses~\cite{Aparicio:2014wxa}, TeV-scale gauginos can arise either from the logarithmically enhanced moduli-mediated mass $M_{1/2} \sim (m_{3/2}/\mathcal V)[\ln(\mpl/m_{3/2})]^{3/2}$~\cite{Aparicio:2014wxa} or from gauge mediation~\cite{Choi:2012ye}. Third, the angular partner of $\phi$ must avoid late decays. This is achieved either if it receives a TeV-scale explicit breaking mass, or if it acts as a massless Peccei--Quinn axion with decay constant $f_a \sim v \sim 10^{10}\,\mathrm{GeV}$. In the axion case, satisfying $\Delta N_{\rm eff} < 0.3$ requires ${\rm Br}(\phi \to aa) \lesssim 9\%$, which holds for $C_\phi \gtrsim 10$.

\section{Conclusion}\label{sec:conclusion}
We have studied a two-stage thermal inflation cosmology in which a PeV-scale first flaton $S$ and a TeV-scale second flaton $\phi$ dilute cosmological moduli while generating a Hz-band stochastic gravitational-wave background. Using numerical $O(3)$ bounce calculations, a continuous four-component Boltzmann evolution with physical flaton decay widths, and bubble-wall reflection dynamics, we determined the expansion history, relic dilution, and gravitational-wave spectrum within a single framework.

Our main results are summarized as follows. First, both stages of thermal inflation end through strongly supercooled first-order phase transitions that complete rapidly near their spinodal temperatures $T_{0,X}$. Because both flaton sectors share the same finite-temperature potential structure, the transition rates obey scale-invariant curves with $\beta/H_* \sim \mathcal O(10^3)$ that depend only logarithmically on the flaton VEVs. Second, the observable gravitational-wave signal comes purely from the second exit and receives contributions from both scalar bubble-wall collisions and shells of ultra-relativistic reflected particles. At Stage 1, the large VEV drives the walls into the runaway regime with $\kappa_S \simeq 1$, and first-stage gravitational waves are diluted during $\mathrm{MD}_S$ and $\mathrm{TI}_2$ to $h^2\Omega_{\rm peak}^{(1)} \lesssim 10^{-33}$. At Stage 2, elastic reflection friction from the trapping bath balances the vacuum pressure and yields an intermediate wall energy fraction $\kappa_\phi \simeq 0.5$--$0.8$, producing a second-exit spectrum peaked near $f \simeq 1.5$--$1.7\,\mathrm{Hz}$. Third, combining primordial modulus dilution, modulus regeneration at the two exits, and BBO detectability selects a bounded parameter window in $(s_0, v)$ together with a closed PeV mass island for $m_S$. For a $1\,\mathrm{TeV}$ modulus satisfying $Y_{\mathcal M} < 10^{-16}$ with $r_1 = 0$, the decay of $S$ sustains the thermal bath between the two stages and isolates $s_0 \in [2.2\times 10^9, 1.0\times 10^{10}]\,\mathrm{TeV}$ and $v \in [8.4\times 10^6, 1.3\times 10^7]\,\mathrm{TeV}$ at $m_S = 3\,\mathrm{PeV}$, while scanning $m_S$ at $v = 10^7\,\mathrm{TeV}$ selects $m_S \in [1.4, 5.1]\,\mathrm{PeV}$. At benchmark P1, the 4-year BBO signal-to-noise ratio reaches ${\rm SNR} = 10.1$ from scalar walls alone and ${\rm SNR} = 31.8$ including reflected shells. The resulting mass hierarchy between the PeV first flaton, the TeV second flaton, and the $1\,\mathrm{TeV}$ modulus also fits naturally within sequestered LVS compactifications without destabilizing the volume modulus.

Because the second stage releases a large entropy factor $\Delta_2 \sim 2\times 10^{11}$, baryogenesis must occur during or after the decay of $\phi$ at $T_{d,\phi} \simeq 0.7$--$1.0\,\mathrm{TeV}$. Viable options include non-thermal resonant leptogenesis from $\phi \to NN$ decays~\cite{Pilaftsis:2003gt} or electroweak baryogenesis in the subsequent radiation era, since $T_{d,\phi}$ exceeds the electroweak scale throughout the allowed window~\cite{Morrissey:2012db}. We leave a detailed study of baryogenesis, along with 3D simulations of GW production from reflected-particle shells, for future work.

\acknowledgments
The authors thank Gürcan Coşgel, Alpcan Bahar, Atakan Tunçel, Saya Mahmoudi, and Ahmet Şekerci for the helpful discussions.

\bibliographystyle{apsrev4-2}
\bibliography{multiPhaseTransition_PeV}

\end{document}